\documentclass[letter,aps,prd,10pt,
preprintnumbers,superscriptaddress,nofootinbib,amsmath,amssymb,floatfix
]{revtex4}
\usepackage{times}
\usepackage{amsmath}
\usepackage{amssymb}
\usepackage{graphicx}
\usepackage{subfigure}
\usepackage{booktabs}
\usepackage{rotating}
\usepackage{longtable}
\usepackage{bm}
\usepackage{float}
\usepackage{epstopdf}
\usepackage{xcolor}
\usepackage{comment}
\usepackage{graphicx}
\usepackage{subfigure}
\usepackage[hidelinks]{hyperref}
\hypersetup{
	colorlinks   = true, 	
	urlcolor     = blue, 	
	linkcolor    = blue, 	
	citecolor   = magenta 	
} 
\usepackage{orcidlink}

\makeatletter

\newcommand{\Rmnum}[1]{\expandafter\@slowromancap\romannumeral #1@}
\makeatother
\makeatletter
\newcommand*{\rom}[1]{\expandafter\@slowromancap\romannumeral #1@}
\makeatother
\begin{document}
	\title{Accretion and Scalar Ringdown Signatures of Regular Black Holes in Nonminimal Einstein–Yang–Mills Gravity}
	\author{Sepehr Hassanabadi\orcidlink{0009-0009-9119-4261}}
\email{sepehrhassanabadi.2000@gmail.com}
\affiliation{Departamento de F\'{\i}sica Te\'orica, At\'omica y Optica and Laboratory for Disruptive \\ Interdisciplinary Science (LaDIS), Universidad de Valladolid, 47011 Valladolid, Spain}
\author{Luis M. Nieto\orcidlink{0000-0002-2849-2647}}
\email{luismiguel.nieto.calzada@uva.es}
\affiliation{Departamento de F\'{\i}sica Te\'orica, At\'omica y Optica and Laboratory for Disruptive \\ Interdisciplinary Science (LaDIS), Universidad de Valladolid, 47011 Valladolid, Spain}
\author{Meng-Yao Zhang\orcidlink{0009-0004-0733-2793}}
\email{myzhang@gzcc.edu.cn}
\affiliation {College of Big Date and Intelligent Engineering, Guizhou University of Commerce, Guiyang 550014, China}
\author{Hao Chen\orcidlink{0000-0002-2848-8912}}
\email{haochen19@zync.edu.cn}
\affiliation{School of Physics and Electronic Science, Zunyi Normal University, Zunyi 563006, China}
\author{Farokhnaz Hosseinifar\orcidlink{0009-0003-7057-451X}}
\email{f.hoseinifar94@gmail.com}
\affiliation{Center for Theoretical Physics, Khazar University, 41 Mehseti Street, Baku, AZ-1096, Azerbaijan}
\author{Hassan Hassanabadi\orcidlink{0000-0001-7487-6898}}
\email{hassanhassanabadi@mail.fresnostate.edu}
\affiliation{Physics Department, California State University, Fresno, CA 93740, USA}
\affiliation{Department   of   Physics, Faculty of Science,  University   of   Hradec   Kr\'{a}lov\'{e}, Rokitansk\'{e}ho   62, 500   03   Hradec   Kr\'{a}lov\'{e},   Czechia}
\affiliation{Khazar University, Department of Physics and Electronics, 41 Mahsati Str, AZ1096, Baku, Azerbaijan}
\begin{abstract}
We study the thermodynamics, thin-disk accretion, and massless scalar ringdown of static, spherically symmetric regular black holes in nonminimal Einstein--Yang--Mills (EYM) theory. The stationary black hole branch ends at a degenerate horizon with vanishing Hawking temperature and positive fixed-charge heat capacity just above extremality. Over the parameter range studied, increasing the effective coupling at fixed magnetic charge shifts the disk inner edge inward and increases the Novikov--Thorne efficiency and peak flux. In a separate finite, optically thin disk model, the direct image dominates the face-on flux, while the relative contributions of the lensed and photon rings depend on the emissivity and disk outer edge. We fit the scalar potential locally with a Rosen--Morse barrier and independently compute the fundamental frequencies by direct integration of the wave equation. Stronger coupling increases the scalar oscillation frequencies and reduces the damping rates for the cases examined.
\end{abstract}
\maketitle
\section{Introduction}\label{Sec1}
The singularity theorems represent a key part of classical general relativity, and state that the gravitational collapse of massive objects leads to a central singularity, in which the curvature invariants diverge and a geodesic incompleteness occurs \cite{penrose1965gravitational,hawking1966occurrence,hawking1970singularities,ellis1977singular}. Although the Schwarzschild and Kerr solutions are robust \cite{chandrasekhar1998mathematical,wald2010general}, the existence of these spacetime singularities remains a challenge that indicates the collapse of classical gravity in the strong-field regime \cite{bambi2019astrophysical}. In an attempt to resolve these features, the concept of regular black holes has been proposed, in which the central singularity is replaced by a non-singular core \cite{ansoldi2008spherical,bronnikov2007regular,bambi2017testing}. Early models, such as Bardeen \cite{bardeen1968non,ayon2000bardeen} and Hayward \cite{hayward2006formation,dymnikova1992vacuum} black holes, showed that by introducing nonlinear electrodynamics or vacuum polarization effects, it is possible to construct spacetime manifolds that are globally regular and preserve the event horizon \cite{bronnikov2018nonlinear}.

Among the various candidates for regular black holes, the nonminimal EYM theory has emerged as an attractive framework \cite{bartnik1988particlelike,anastasiou2014yang}. By  considering the nonminimal coupling between the gauge fields and the curvature of spacetime, this model offers a self-consistent mechanism to avoid the singularity while including complex internal structures. The EYM framework supports various regular configurations, and offers a basis for testing the compatibility of singularity-free gravity with current astrophysical observations \cite{bambi2019astrophysical}.

The study of nonminimal EYM black holes has recently witnessed significant advancements across diverse theoretical and phenomenological domains. Extensive investigations have been conducted regarding the thermodynamic stability of these solutions, incorporating the effects of thermal fluctuations and phase transitions \cite{singh20214d, du2024barrow, hendi2018ads, du2023nonlinearity, du2023restricted, du2025thermodynamics, ali2025probing, sadeghi2024phase, stetsko2021static, stetsko2020statics, jawad2017effects, sadeghi2023holographic, sadeghi2023holographica,hosseinifar2026study}. Furthermore, researchers have explored the astrophysical signatures of these objects, including the topology of the photon sphere \cite{sadeghi2024role}, gravitational lensing effects \cite{liu2019probing, zhang2023strong}, and optical properties characterized by geodesic motion \cite{chen2026geodesic}.

Moreover, the spectral features of accretion disks are important for testing non-singular black hole geometries. The study of radiation efficiency and thin disk profiles, pioneered by the seminal work of Novikov and Thorne \cite{novikov1973astrophysics,thorne1974disk,page1974disk}, has become a key way for evaluating spacetime metrics. In the case of regular and nonlinear black hole solutions, research on the innermost stable circular orbit (ISCO) and energy flux distribution has shown notable deviations from the standard Schwarzschild metric \cite{ditta2023constraining,chen2026geodesic,kurmanov2024accretion,khoshrangbaf2025accretion,abbas2023accretion,boshkayev2024luminosity,li2025observational}. Comparing these emission spectra with observational data from X-ray binaries offers a strong way to limit the regularization parameters and assess the physical validity of nonminimal EYM configurations \cite{bambi2013testing,tripathi2022testing,bambi2017testingt}.

The perturbative and dynamic nature of nonminimal EYM black holes has also been a focal point of recent research. The analysis of quasinormal modes (QNMs) and their role as spectral fingerprints has been extensively documented in the literature, covering aspects of ringdown, greybody factors, and quasi-resonances \cite{lutfuouglu2025non,jusufi2021quasinormal,gogoi2024constraints, rincon2024quasinormal, dubinsky2025long, pu2023quasinormal, al2023greybody,delhom2019absorption}. Simultaneously, the dynamical behavior related to the ergosphere, quasiperiodic oscillations, and precessional motion has provided crucial constraints on the parameter space of regular black holes \cite{rayimbaev2021regular, ali2026precessions, rayimbaev2021dynamics, balakin2016magnetic}. Furthermore, recent advancements have expanded the scope to include Topological Thermodynamics and Lyapunov exponents \cite{ajith2025euclidean, noori2026magnetic}, as well as broader features such as tidal effects, phase structures, and other features \cite{colleaux2018nonpolynomial, yuennan2025traversable, hu2025holographic, stetsko2020static, colleaux2019regular, edery2018gravitating, sadeghi2026hydrodynamics, bouzenada2026phase, huo2026tidal, stetsko2020staticd, azam2017geodesic, li2022generalized, protter2018loop, meng2017black, balakin2020nonminimal, hendi2019thermodynamic, du2023photon, muniz2025einstein}. Despite these comprehensive studies, it is useful to compare how the same metric parameters affect the thin-disk observables and the test-field spectrum on the black hole branch.

In this work, we provide an analysis of nonminimal EYM regular black holes. Section~\ref{Sec2} gives the horizon domain, extremal mass and radius, and fixed-charge heat capacity. In Section \ref{Sec3}, we investigate the accretion disk dynamics, calculating the ISCO, energy flux distribution, and the resulting spectral luminosity.
Additionally, in Section \ref{Sec5} we perform a ray-tracing analysis to evaluate the face-on observational appearance of the accretion disk, quantifying the specific contributions from the lensed and photon ring components.
Section~\ref{Sec4} presents the massless test-scalar modes, compares the analytical fit with direct numerical integration, and examines scalar mode stability. Finally, Section \ref{Sec10} concludes the paper with a summary of our findings.

\section{Spacetime Geometry and Extremality}\label{Sec2}
\begin{figure}[ht!]
	\centering
	\includegraphics[scale = .7]{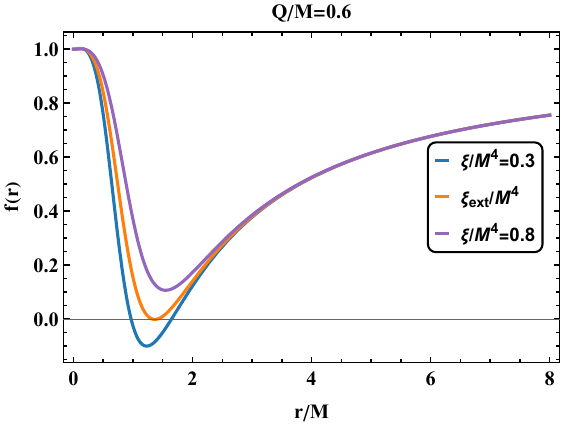} \hspace{-0.2cm}\\
	\caption{Metric function at fixed $Q/M=0.6$. The three curves illustrate the subextremal, extremal, and horizonless geometries. The horizonless curve is included for comparison.}
	\label{fig:fr}
\end{figure}

In the study by Balakin, Lemos, and Zayats \cite{balakin2016regular}, the authors addressed the singularity problem in general relativity by constructing regular black hole solutions through a nonminimal coupling between the EYM system and the spacetime curvature.
In this vein, we consider a static, spherically symmetric spacetime, described by the line element
\begin{equation}\label{ds2}
	ds^2=-f(r) dt^2+1/f(r)\,dr^2+r^2 d\theta^2+r^2\sin^2\theta d\phi^2.
\end{equation}
where the metric function represents the gravitational potential determined by the nonminimal EYM field equations as \cite{balakin2016regular}
\begin{equation}\label{fr}
	f(r)=1+\frac{r^4 }{2 \xi +r^4}\left(\frac{Q^2}{r^2}-\frac{2 M}{r}\right)
\end{equation}
In this regularized framework, the behavior of $f(r)$ near the origin prevents the formation of the curvature singularity typically encountered in standard general relativity.
The parameters $M$ and $Q$ are the geometrized mass and magnetic charge. The effective coupling in Eq.~\eqref{fr} is $\xi=qQ^2$, where $q$ is the curvature-coupling parameter of Ref.~\cite{balakin2016regular}. Thus $q$ has units of length squared and $\xi$ has units of length to the fourth power. The scans in $Q$ and $\xi$ specify the lapse directly. A scan at fixed $q$ follows $\xi=qQ^2$. Setting $\xi=0$ recovers Reissner--Nordstr\"om (RN), and taking $Q=0$ at finite $q$ gives Schwarzschild.
Figure \ref{fig:fr} illustrates the behavior of $f(r)$ for a fixed magnetic charge $Q/M=0.6$ under various values of the coupling parameter $\xi/M^4$.
For $\xi>0$, $f(r)$ tends to one at both the regular center and infinity. To specify the horizon domain, let $x=r/M$, $e=Q/M$, and $\hat{\xi}=\xi/M^4$. The horizon equation is $x^4-2x^3+e^2x^2+2\hat{\xi}=0$. Its outer positive stationary point determines the double-root boundary
\begin{subequations}
	\begin{align}
x_{\rm e}&
=\frac{3+\sqrt{9-8e^2}}{4},\\
\hat{\xi}_{\rm ext}&
=\frac{x_{\rm e}^3(x_{\rm e}-1)}{2}.
	\end{align}
\end{subequations}
The black hole domain of the lapse satisfies $0\le e\le1$ and $0\le\hat{\xi}\le\hat{\xi}_{\rm ext}(e)$. For $Q=0$ at finite $q$, only $\hat{\xi}=0$ belongs to the EYM family. At fixed $0<e<1$, the two roots merge at $\hat{\xi}_{\rm ext}$, and larger couplings give horizonless configurations. All black hole disk and scalar-mode results below use parameters within this domain.

\begin{figure}[ht!]
	\centering
	\includegraphics[scale = .5]{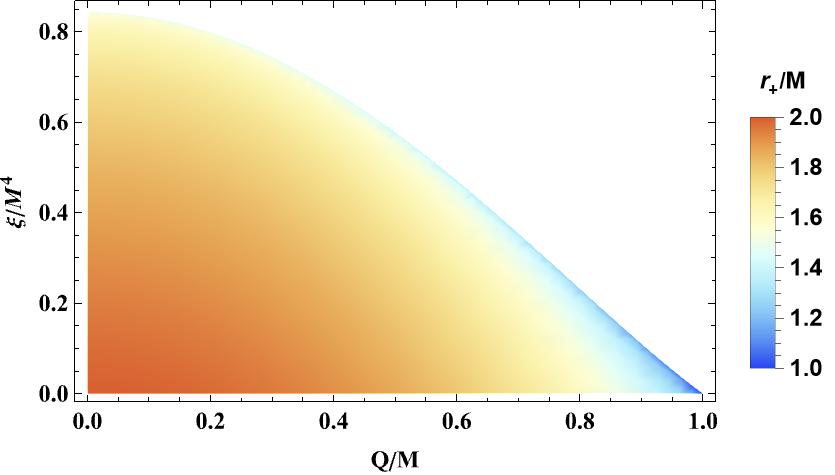} \hspace{-0.2cm}\\
	\caption{Variation of the event horizon in terms of black hole parameters. The boundary between the colored region and the white region (no-horizon regime) indicates the critical threshold where the black hole becomes extremal.}
	\label{fig:rh}
\end{figure}

The event horizon of the black hole is obtained by solving the equation $f(r_+)=0$. Figure \ref{fig:rh} presents the variations of the event horizon with respect to $Q/M$ and $\xi/M^4$.
It is evident that an increase in either $Q/M$ or $\xi/M^4$ leads to a reduction in the size of the event horizon.
This implies that the nonminimal coupling adds a repulsive geometric term that opposes gravitational collapse. This change shifts the event horizon inward.

\begin{figure}[ht!]
	\centering
	\includegraphics[scale = .7]{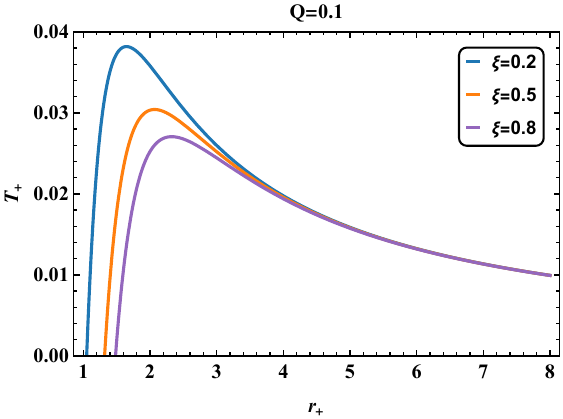} \hspace{-0.2cm}\\
	\caption{Hawking temperature on the outer-horizon branch at fixed $Q$, for three choices of $\xi$. Each curve starts at zero temperature at the extremal radius.}
	\label{fig:TH}
\end{figure}

\begin{figure}[ht!]
	\centering
	\includegraphics[scale = .5]{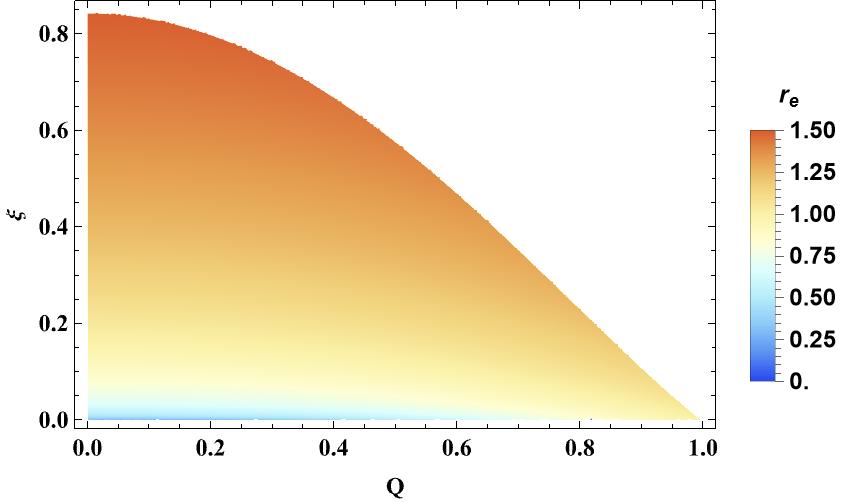} \hspace{0.2cm}
	\includegraphics[scale = .5]{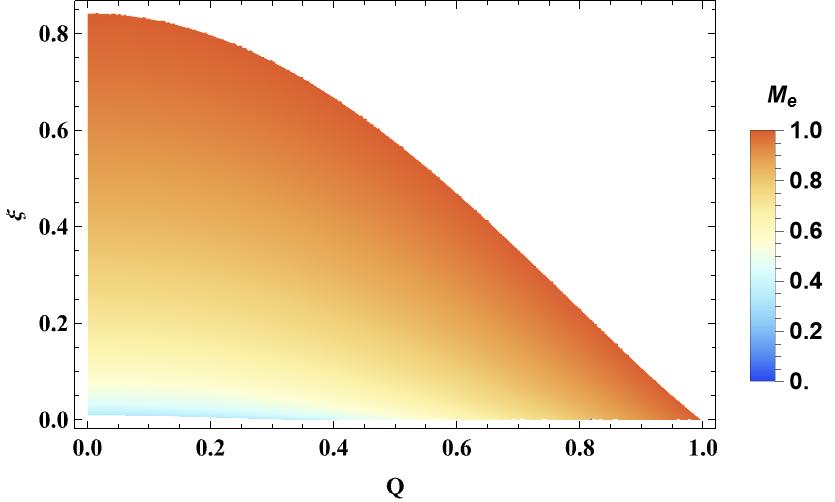} \hspace{-0.2cm}\\
	\caption{Extremal horizon radius and mass as functions of $Q$ and $\xi$.}
	\label{fig:rem}
\end{figure}

The mass of the black hole can be expressed as a function of the event horizon radius by rearranging $f(r_+)=0$
\begin{equation}
	M_+=\frac{r_+^4 +Q^2 r_+^2+2 \xi}{2 r_+^3}
\end{equation}
In the limit $\xi \to 0$, this expression recovers the mass-radius relation of the RN metric. Using this mass relation, the Hawking temperature $T_+$ is calculated as \cite{hawking1974black,hawking1983thermodynamics}
\begin{equation}
	T_+=\frac{\partial_r f(r)}{4\pi}\bigg|_{r=r_+}=\frac{r_+^4 -Q^2 r_+^2-6 \xi}{4 \pi  r_+^5+8 \pi  \xi  r_+}
\end{equation}
As $\xi \to 0$, $T_+$ converges to the Hawking temperature of the RN black hole.
Figure \ref{fig:TH} displays the variations of $T_+$ for different values of $\xi$.
At fixed $Q$ and $\xi$, the zero of $T_+$ coincides with a double root of $f$. Its radius is
\begin{equation}
  r_{\rm e}=\sqrt{\frac{Q^2+\sqrt{Q^4+24\xi}}{2}}.
\end{equation}
Evaluating the horizon mass at this radius gives
\begin{equation}
  M_{\rm e}=\frac{2r_{\rm e}^{\,2}+Q^2}{3r_{\rm e}}.
\end{equation}
Figure~\ref{fig:rem} shows the extremal radius and mass as functions of $Q$ and $\xi$.
A local thermodynamic check is the heat capacity $C_{Q,\xi}=(\partial M_+/\partial T_+)_{Q,\xi}$. With $N(r)=r^4-Q^2 r^2-6\xi$, one has $dM_+/dr_+=N(r_+)/(2r_+^4)$ and $T_+=N(r_+)/[4\pi r_+(r_+^4+2\xi)]$. At $r_{\rm e}>0$, $N'(r_{\rm e})>0$ and $T_+'(r_{\rm e})>0$. The leading response is
\begin{equation}
  C_{Q,\xi} =
  \frac{2\pi(r_{\rm e}^4+2\xi)}{r_{\rm e}^3}(r_+-r_{\rm e})
  +O\!\left((r_+-r_{\rm e})^2\right).
\end{equation}
The near-extremal outer branch therefore has positive heat capacity at fixed $Q$ and $\xi$. At large radii $T_+\sim 1/(4\pi r_+)$ and $C_{Q,\xi}$ is negative. These signs describe the local thermal response of the stationary solutions. An evaporation endpoint would require an evolution calculation with semiclassical backreaction. The scalar perturbation analysis in Section~\ref{Sec4} addresses a separate stability question.
\section{Accretion Disk Dynamics and Radiation Signature}\label{Sec3}
\begin{figure}[ht!]
	\centering
	\includegraphics[scale = .55]{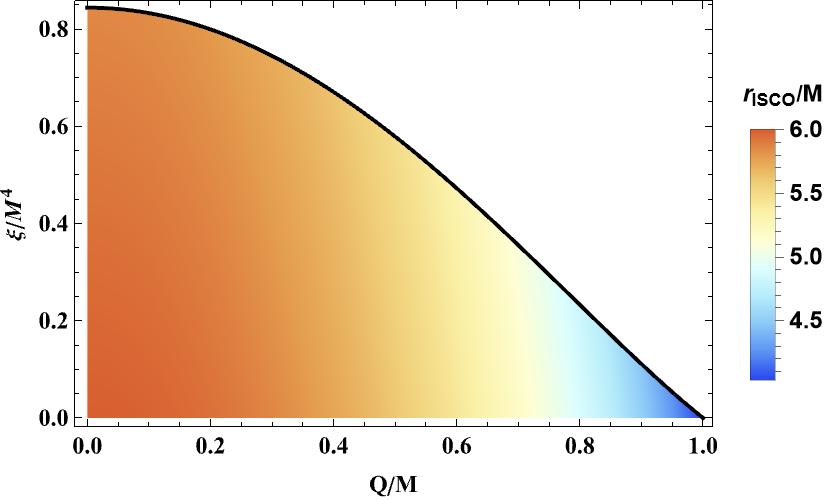} \hspace{-0.2cm}\\
	\caption{ISCO radius on the black hole branch as a function of $Q/M$ and $\xi/M^4$. The black line gives the extremality bound and the blank region above it is horizonless.}
	\label{fig:AD_ISCO}
\end{figure}

\begin{figure}[ht!]
	\centering
	\includegraphics[scale = .7]{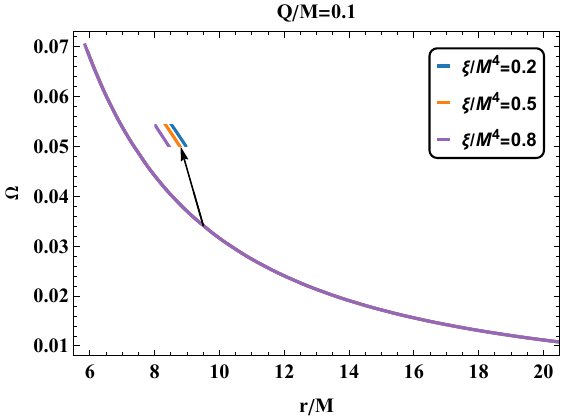} \hspace{0.2cm}
	\includegraphics[scale = .7]{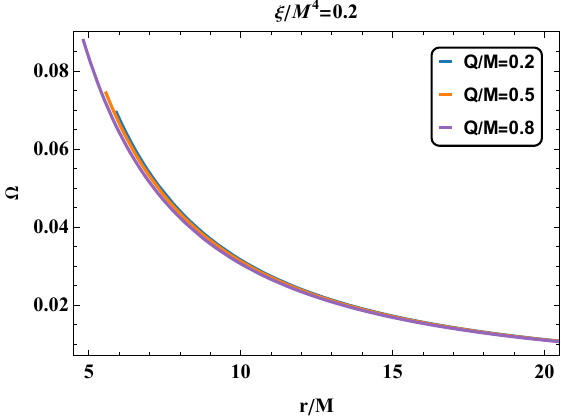} \hspace{-0.2cm}\\
	\caption{The angular velocity of the test particle in circular orbits as a function of the radial coordinate for various values of the magnetic charge and coupling parameter.}
	\label{fig:AD_Omega}
\end{figure}

\begin{figure}[ht!]
	\centering
	\includegraphics[scale = .7]{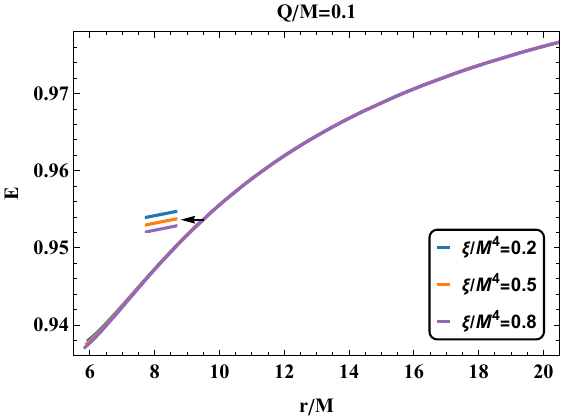} \hspace{0.2cm}
	\includegraphics[scale = .7]{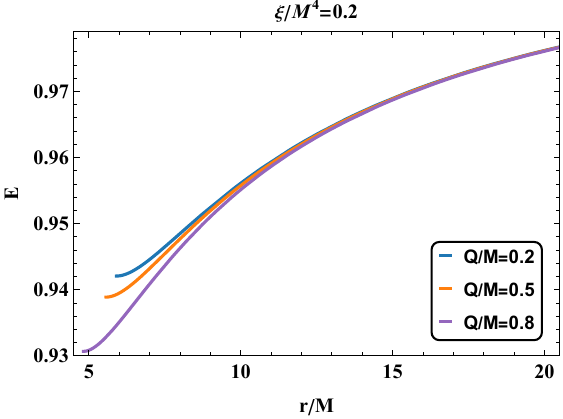} \hspace{-0.2cm}\\
	\caption{Radial profiles of specific energy for test particles in the accretion disk considering various selections of black hole parameters.}
	\label{fig:AD_E}
\end{figure}

\begin{figure}[ht!]
	\centering
	\includegraphics[scale = .7]{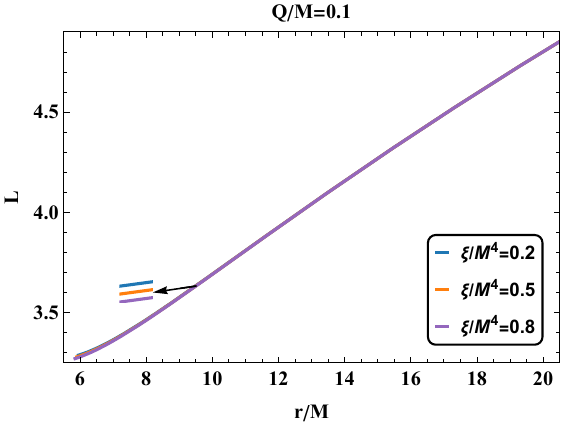} \hspace{0.2cm}
	\includegraphics[scale = .7]{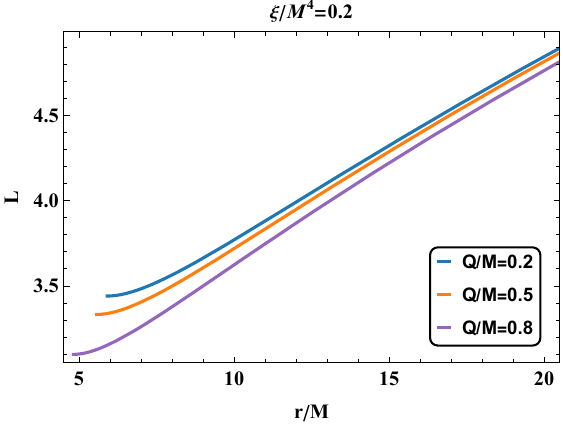} \hspace{-0.2cm}\\
	\caption{Radial dependence of the specific angular momentum for different configurations of the black hole parameters.}
	\label{fig:AD_L}
\end{figure}

To analyze the radiation properties and astrophysical signatures of the black hole, we employ the standard Novikov-Thorne model \cite{novikov1973astrophysics,thorne1974disk,page1974disk}, which describes the accretion process for a geometrically thin disk residing on the equatorial plane $(\theta = \pi/2)$. In this framework, we assume the plasma particles follow nearly circular geodesic orbits. The motion of these test particles in the given static, spherically symmetric spacetime is governed by the Lagrangian \cite{perlick2018black}
\begin{eqnarray}\label{LagSh}
	\mathcal{L}(x,\,\dot{x})=\frac{1}{2}\left(-f(r)\dot{t}^2+\frac{\dot{r}^2}{f(r)}+r^2\dot{\phi}^2\right),\qquad x^\mu=(t,\,r,\,\phi)
\end{eqnarray}
where the dot denotes differentiation with respect to the proper time. Applying the Euler-Lagrange equations to this Lagrangian yields two constants of motion associated with the spacetime symmetries as
\begin{eqnarray}\label{MotionCons}
	E=-\frac{\partial\mathcal{L}}{\partial\dot{t}},\qquad L =\frac{\partial\mathcal{L}}{\partial\dot{\phi}}.
\end{eqnarray}
Thus, for massive particles effective potential is computed from
\begin{equation}\label{trajj}
	\frac{1}{2}\dot{r}^2+\frac{1}{2}\left(1+\frac{L^2}{r^2}\right)f(r)=\frac{1}{2}E^2\longrightarrow V_{\text{eff}}(r)=\frac{f(r)}{2}\left(1+\frac{L^2}{r^2}\right)
\end{equation}
Circular orbits satisfy $V_{\rm eff}=E^2/2$ and $\partial_r V_{\rm eff}=0$, with the radial derivatives taken at fixed $L$. Stable orbits have $\partial_r^2 V_{\rm eff}>0$. The disk inner edge is set by the marginally stable orbit on the branch connected to infinity, where $\partial_r^2 V_{\rm eff}=0$
\begin{equation}\label{ISCO}
	\big[f(r)\big(r f''(r)+3 f'(r)\big)-2r[f'(r)]^2\big]_{r=r_{\rm ISCO}}=0.
\end{equation}
As shown in Figure \ref{fig:AD_ISCO}, the ISCO radius decreases as the magnetic charge and the nonminimal coupling parameter increase.
This behavior suggests that the nonminimal interaction modifies the gravitational potential well, allowing the accretion disk to extend closer to the event horizon. Interestingly, although the ISCO radius shows sensitivity to the magnetic charge, the effect of the coupling parameter is rather subtle, indicating that the intensity of the gauge field has a more dominant role in determining the shape of the inner boundary of the accretion flow.
\\
Proceeding to the dynamics of the orbiting particles, we calculate the angular velocity as \cite{chen2026geodesic}
\begin{equation}\label{omega}
	\Omega=\sqrt{\frac{\partial_r f(r)}{2r}}=\frac{\sqrt{M r \left(r^4-6 \xi \right)-Q^2 \left(r^4-2 \xi \right)}}{2 \xi +r^4}
\end{equation}
The radial profile of $\Omega$ is illustrated in Figure \ref{fig:AD_Omega}.
We observe that increasing either the magnetic charge or the coupling parameter leads to a reduction in the angular velocity at any fixed radius. This deceleration arises because the nonminimal coupling modifies the effective radial gradient of the gravitational potential.
\\
Following this, we characterize the energy and angular momentum of the particles within the accretion disk, calculated as \cite{chen2026geodesic}
\begin{equation}
	\begin{aligned}
	E&=\frac{f(r)}{\sqrt{f(r)-r^2\Omega^2(r)}}=\frac{r^2 \left(r (r-2 M)+Q^2\right)+2 \xi}{\sqrt{M \left(2 \xi  r^3-3 r^7\right)+2 Q^2 r^6+\left(2 \xi +r^4\right)^2}}
	\end{aligned}
\end{equation}
and
\begin{equation}
	\begin{aligned}
	L&=\frac{r^2\Omega(r)}{\sqrt{f(r)-r^2\Omega^2(r)}}=\frac{r^2 \sqrt{M r \left(r^4-6 \xi \right)-Q^2 \left(r^4-2 \xi \right)}}{\sqrt{M \left(2 \xi  r^3-3 r^7\right)+2 Q^2 r^6+\left(2 \xi +r^4\right)^2}}
	\end{aligned}
\end{equation}
The radial variations of these quantities are presented in Figure \ref{fig:AD_E} and \ref{fig:AD_L}.
For the specific energy, depicted in Figure \ref{fig:AD_E}, an increase in $Q/M$ or $\xi/M^4$ leads to a decrease in the energy of the orbiting particles. As $r \to \infty$, the energy converges to unity, consistent with the asymptotic flatness of the spacetime geometry. This convergence is expected, as the influence of the nonminimal coupling terms decays at large distances. Similarly, Figure \ref{fig:AD_L} demonstrates that the specific angular momentum decreases as $Q/M$ and $\xi/M^4$ increase. A smaller specific energy at the ISCO implies a larger binding energy per unit rest mass available to be radiated.
Furthermore, we quantify the radiation of the disk through the efficiency parameter, defined as \cite{kurmanov2022accretion}
\begin{equation}
	\eta=1-E(r_{\rm ISCO}).
\end{equation}
We compute $E(r)=f(r)/\sqrt{f(r)-r f'(r)/2}$ at the exterior ISCO and use $\eta$ for the zero-torque Novikov--Thorne efficiency, neglecting photon capture. In the RN limit, $x=r_{\rm ISCO}/M$ is the largest root of $x^3-6x^2+9e^2 x-4e^4=0$. It gives $\eta=1-\sqrt{8/9}=5.72\%$ for Schwarzschild and $\eta=1-\sqrt{27/32}=8.14\%$ for extremal RN. At the plotted charges $Q/M=0.2$, $0.5$, and $0.8$, the RN intercepts are $5.77\%$, $6.08\%$, and $6.87\%$, respectively.
\begin{figure}[ht!]
	\centering
	\includegraphics[scale = .63]{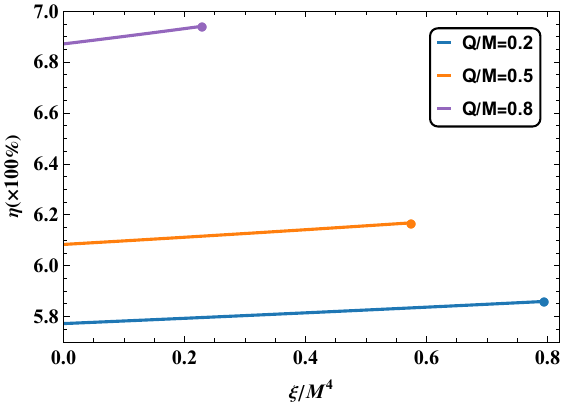} \hspace{-0.2cm}\\
	\caption{Radiative efficiency of the Novikov--Thorne disk on the black hole branch. Each curve ends at its charge-dependent extremality bound (filled symbol). The intercepts at $\xi=0$ are the RN values.}
	\label{fig:AD_Eff}
\end{figure}
At fixed charge, the efficiency increases modestly with $\xi/M^4$ in Fig.~\ref{fig:AD_Eff}. Over the cases plotted, the charge produces the larger change.

\begin{figure}[ht!]
	\centering
	\includegraphics[scale = .7]{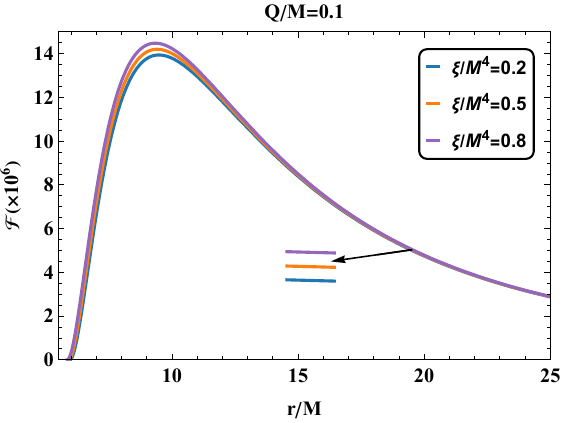} \hspace{0.2cm}
	\includegraphics[scale = .7]{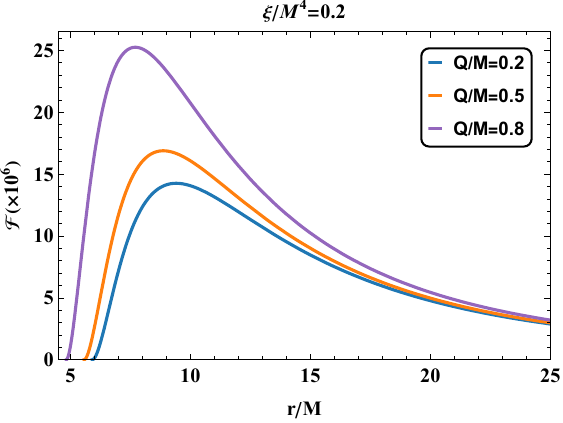} \hspace{-0.2cm}\\
	\caption{Radial distribution of the energy flux emitted from the accretion disk. The flux reaches its peak intensity near the ISCO before decreasing at larger radial distances.}
	\label{fig:AD_Flux}
\end{figure}

\begin{figure}[ht!]
	\centering
	\includegraphics[scale = .7]{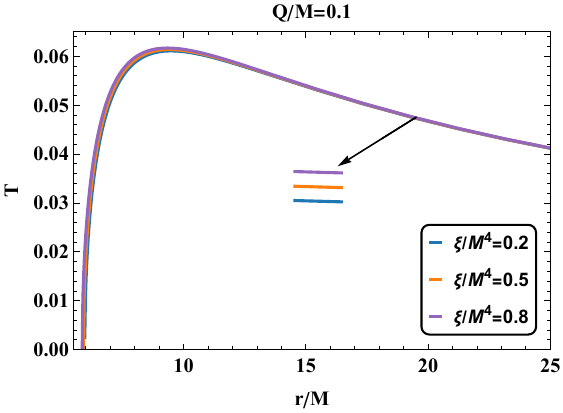} \hspace{0.2cm}
	\includegraphics[scale = .7]{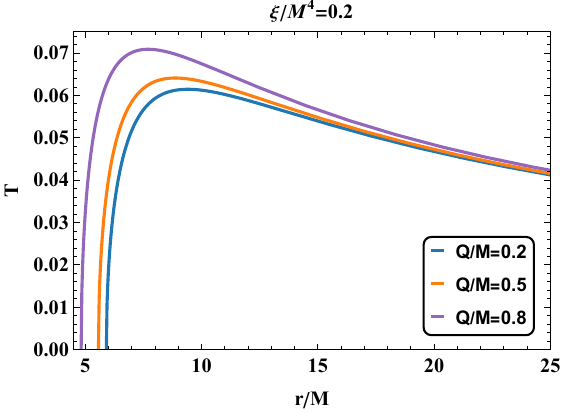} \hspace{-0.2cm}\\
	\caption{The radiation temperature profile of the accretion disk. Higher values of $Q/M$ and $\xi/M^4$ shift the peak temperature toward the event horizon.}
	\label{fig:AD_Temp1}
\end{figure}

\begin{figure}[ht!]
	\centering
	\includegraphics[scale = .5]{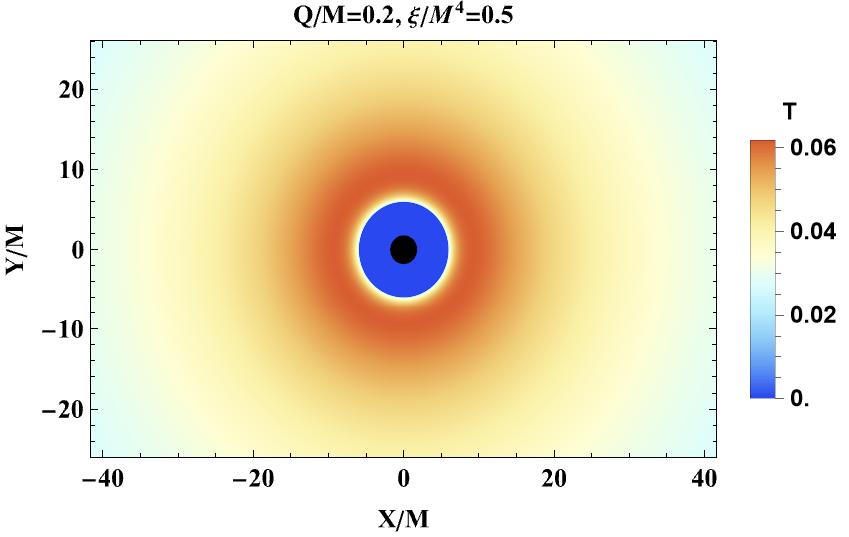} \hspace{-0.2cm}\\
	\caption{Two-dimensional temperature distribution of the accretion disk in the XY-plane, calculated for fixed parameters $Q/M=0.5$ and $\xi/M^4=0.2$.}
	\label{fig:AD_Temp2}
\end{figure}

\begin{figure}[ht!]
	\centering
	\includegraphics[scale = .5]{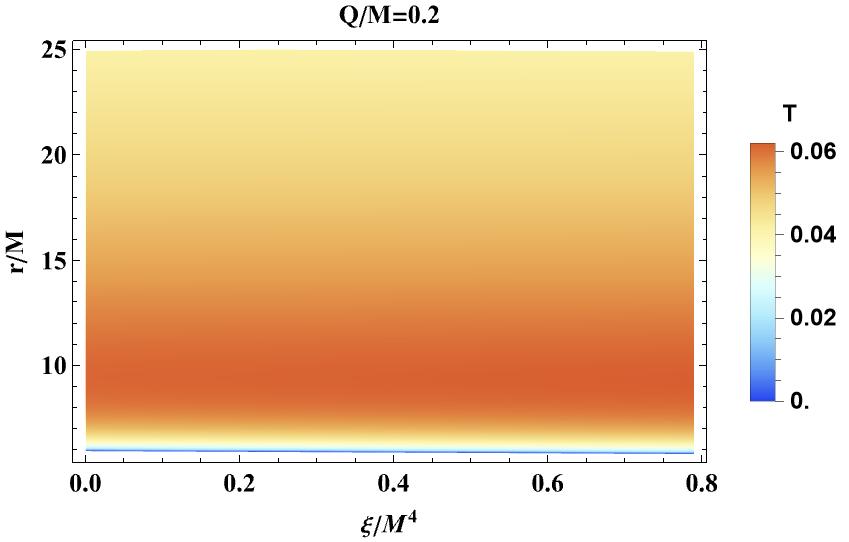} \hspace{0.2cm}
	\includegraphics[scale = .5]{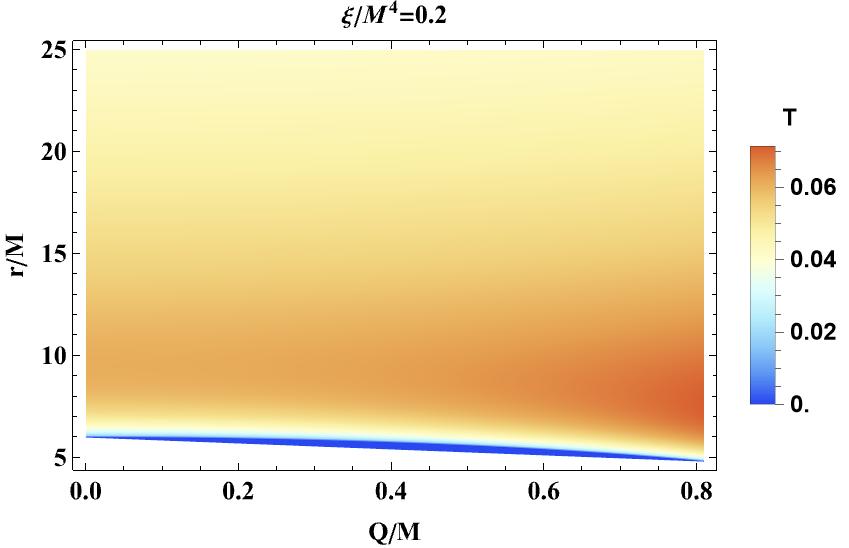} \hspace{-0.2cm}\\
	\caption{Variations of the radiation temperature with respect to changes in the magnetic charge and coupling parameter.}
	\label{fig:AD_Temp3}
\end{figure}

\begin{figure}[ht!]
	\centering
	\includegraphics[scale = .7]{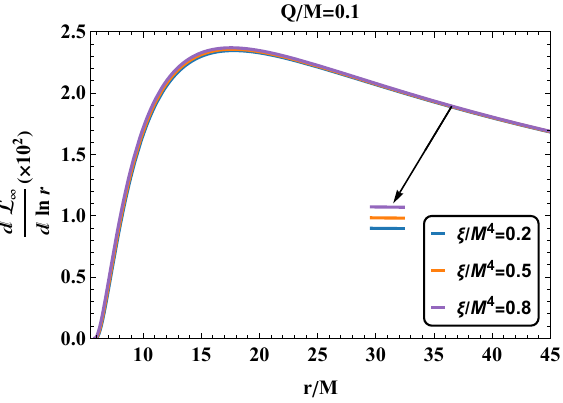} \hspace{0.2cm}
	\includegraphics[scale = .7]{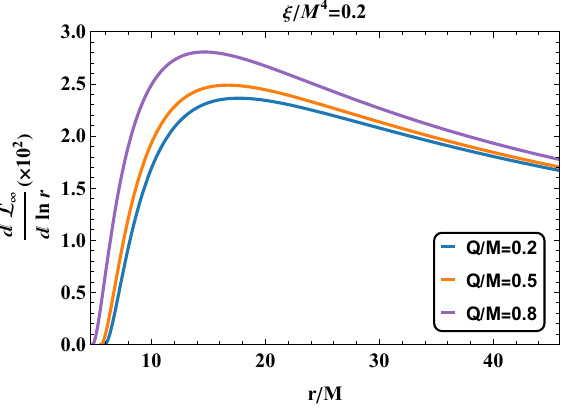} \hspace{-0.2cm}\\
	\caption{Radial profile of the differential luminosity, illustrating the power output distribution of the accretion disk.}
	\label{fig:AD_DLum}
\end{figure}

\begin{figure}[ht!]
	\centering
	\includegraphics[scale = .7]{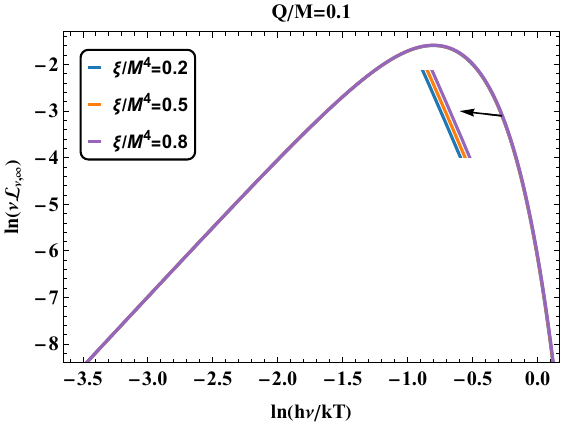} \hspace{0.2cm}
	\includegraphics[scale = .7]{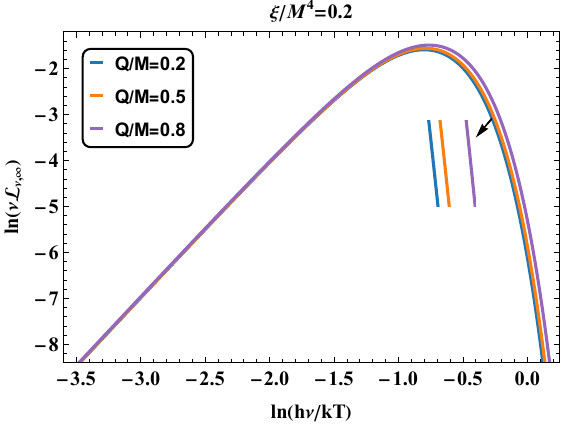} \hspace{-0.2cm}\\
	\caption{Spectral luminosity of the accretion disk, showing the enhancement in observational intensity for larger values of $Q/M$ and $\xi/M^4$.}
	\label{fig:AD_SLum}
\end{figure}

To further investigate the energetic characteristics of the disk, we compute the radiation energy flux. Based on the Novikov-Thorne framework, the energy flux emitted from the disk surface is given by \cite{novikov1973astrophysics,page1974disk}
\begin{eqnarray}\label{flux}
	\mathcal{F}(r)=-\frac{\dot M}{4\pi r}\frac{\Omega'(r)}{[E(r)-\Omega(r)L(r)]^2}\int_{r_{\rm ISCO}}^r [E(s)-\Omega(s)L(s)]L'(s)\,ds.
\end{eqnarray}
Here $\dot M$ is the steady rest-mass accretion rate. The flux profiles use the common normalization $M=\dot M=1$. As depicted in Figure \ref{fig:AD_Flux}, the energy flux initiates at the ISCO, where it vanishes due to the zero-torque boundary condition, rises steeply to a maximum, and subsequently exhibits a slow decay at larger radii.
It is observed that increasing $Q/M$ and $\xi/M^4$ not only amplifies the maximum value of the flux but also shifts the peak position toward smaller radial coordinates. Physically, this behavior arises because the nonminimal coupling modifies the gravitational potential gradient, forcing particles to release a higher fraction of their binding energy within a more confined region near the event horizon.
\\
The radiation temperature of the accretion disk $T(r)$, which is directly related to the energy flux through the Stefan-Boltzmann law, is derived from
\begin{eqnarray}\label{radtemp}
	\mathcal{F}(r)=\sigma_{\rm SB}T^4(r),
\end{eqnarray}
where $\sigma_{\rm SB}$ denotes the Stefan-Boltzmann constant.
Figure \ref{fig:AD_Temp1} demonstrates that the temperature profile follows a trend similar to the energy flux, rapidly reaching a maximum shortly after the ISCO before slowly decaying. Increasing $Q/M$ and $\xi/M^4$ elevates the maximum temperature and shifts the peak toward the event horizon.
Figure \ref{fig:AD_Temp2} provides a 2D visualization of the temperature distribution in the XY-plane for fixed parameters $Q/M=0.5$ and $\xi/M^4=0.2$, explicitly showing the thermal intensity peaking near the inner edge and attenuating radially outward.
Furthermore, Figure \ref{fig:AD_Temp3} illustrates the sensitivity of the temperature profile to variations in the black hole parameters. The effect of higher $Q/M$ and $\xi/M^4$ results in a hotter accretion disk in the inner regions.
This heating is a direct consequence of the steeper gravitational potential gradient, which forces the infalling matter to reach higher temperatures.
\\
We also calculate the differential luminosity as \cite{novikov1973astrophysics,page1974disk}
\begin{equation}
	\frac{d \mathcal{L}_\infty}{d \ln r}=4\pi r^2 E(r) \mathcal{F}(r),
\end{equation}
As shown in Figure \ref{fig:AD_DLum}, the differential luminosity exhibits a profile similar to the energy flux, characterized by a rapid rise to a global maximum followed by a gradual decay.
Consistent with our previous observations, an increase in $Q/M$ and $\xi/M^4$ leads to a higher differential luminosity with a peak shifted toward the black hole. This trend confirms that the modified spacetime structure concentrates the gravitational energy release, making the inner disk more luminous.
\\
Finally, we evaluate the spectral luminosity which provides the observational signature of the disk across the frequency spectrum, defined as \cite{boshkayev2020accretion,boshkayev2022accretiond,boshkayev2021luminosity}
\begin{equation}\label{slum}
	\begin{aligned}
		\nu\mathcal{L}_{\nu,\infty}&=\frac{60}{\pi^3}\int_{r_{\rm ISCO}}^\infty 
		r E(r)\frac{\left(u(r)y\right)^4}{e^{\left(u(r)y/\mathcal{F}(r)^{1/4}\right)}-1}d r,\qquad \text{where}\qquad u(r)=\frac{1}{\sqrt{f(r)-r^2\Omega^2(r)}},\;\text{and}\; y=\hbar\nu/(k T).
	\end{aligned}
\end{equation}
The behavior of the spectral luminosity is illustrated in Figure \ref{fig:AD_SLum}.
It is evident that larger values of the magnetic charge and the nonminimal coupling result in a higher spectral luminosity across the relevant range of frequencies. This enhancement is driven by the fact that the modified gravitational field increases the efficiency of energy extraction from the orbiting matter. Consequently, these results suggest that nonminimal regular black holes possess unique observational fingerprints that could potentially be distinguished from standard black hole solutions through precision X-ray spectroscopic observations.

\section{Thin Disk Images, Transfer Functions, and Ring Decomposition}
\label{Sec5}
The Novikov--Thorne calculation presented above determines the local energy flux of a
geometrically thin, optically thick disk.  To examine the horizon-scale morphology, we
now consider a complementary toy model in which the source is a geometrically and
optically thin emitting layer in the equatorial plane.  This distinction is important:
the phenomenological intensity introduced below is used only for ray-traced images and
should not be identified with the Novikov--Thorne flux in Eq.~\eqref{flux}.  We place a distant
observer on the symmetry axis, so that the image is circularly symmetric.  This face-on
configuration isolates the effects of gravitational lensing and avoids the additional
azimuthal asymmetry produced by the line-of-sight Doppler effect
\cite{GrallaHolzWald2019,HeGuoTanLi2022}.
The inclined-disk appearance of the same nonminimal Einstein--Yang--Mills geometry was
recently investigated in Ref.~\cite{ChenLiKuang2026}.  The purpose of the present
subsection is therefore deliberately complementary: we retain the ISCO truncation used
in our Novikov--Thorne analysis, compare two ISCO-normalized radial decay laws, and
quantify the flux carried by each image order.

For a photon of energy $E_{\gamma}$ and total angular momentum $L_{\gamma}$, we define
the impact parameter $b=L_{\gamma}/E_{\gamma}$.  The null radial equation associated
with the metric function in Eq.~\eqref{fr} is
\begin{equation}
	\left(\frac{dr}{d\lambda}\right)^2
	=E_{\gamma}^{2}\left[1-\frac{b^2 f(r)}{r^2}\right],
	\qquad
	\frac{d\varphi}{dr}
	=\pm\frac{b}{r^2\sqrt{1-b^2 f(r)/r^2}},
	\label{eq:null_ray_image}
\end{equation}
where $\varphi$ denotes the polar angle in the plane of the photon trajectory.  The
unstable photon orbit and its critical impact parameter follow from
\begin{equation}
	r_{\rm ph}f'(r_{\rm ph})-2f(r_{\rm ph})=0,
	\qquad
	b_{\rm c}=\frac{r_{\rm ph}}{\sqrt{f(r_{\rm ph})}}.
	\label{eq:photon_sphere_image}
\end{equation}
The circle $b=b_{\rm c}$ is the critical curve on the observer's screen.  It should not
be confused with the boundary of the central brightness depression, whose apparent
size also depends on the inner edge and emissivity of the disk
\cite{GrallaHolzWald2019}.

We trace every ray backward from the observer.  Its $m$th intersection with the
equatorial disk occurs when
\begin{equation}
	\varphi_m=\frac{(2m-1)\pi}{2},
	\qquad r_m=r_m(b),
	\label{eq:transfer_condition}
\end{equation}
which defines the transfer function $r_m(b)$.  The first intersection ($m=1$) gives the
direct image, the second ($m=2$) gives the lensed, or lensing, ring, and the third
($m=3$) gives the photon-ring contribution.  Equivalently, if
$n(b)=\Delta\varphi/(2\pi)$ is the angular advance in units of a full orbit, direct rays have
$n<3/4$, lensed-ring rays have $3/4<n<5/4$, and photon-ring rays have $n>5/4$
\cite{GrallaHolzWald2019}.  The increasingly steep slope $|dr_m/db|$ for higher $m$
expresses their strong demagnification; consequently, the third and later images occupy
exponentially narrow intervals of $b$.

We compare two ISCO-normalized emissivities on a disk with a finite outer
radius $r_{\rm out}$. The fiducial model uses $r_{\rm out}=50M$ for both indices.
\begin{equation}
	\mathcal{I}_{\rm e}^{(p)}(r)
	=\mathcal{I}_0
	\left[\frac{M}{r-r_{\rm ISCO}+M}\right]^p
	\Theta(r-r_{\rm ISCO})\Theta(r_{\rm out}-r),
	\qquad p=2,\;3.
	\label{eq:isco_emissivity_models}
\end{equation}
Both profiles have the same intensity at the inner edge and vanish outside
$r_{\rm ISCO}\le r\le r_{\rm out}$. The cubic profile decreases more rapidly with radius.

Liouville's theorem implies that $I_{\nu}/\nu^3$ is conserved along each ray.  Thus the
frequency-integrated intensity transforms as
$\mathcal{I}_{\rm o}=g^4\mathcal{I}_{\rm e}$, where $g=\nu_{\rm o}/\nu_{\rm e}$.  For the
face-on observer, the photon has zero angular momentum about the disk axis.  For matter
on a circular orbit, employing Eq. \eqref{omega}
\begin{equation}
	g=\frac{1}{u(r)}=\sqrt{f(r)-\frac{r f'(r)}{2}},
	\label{eq:faceon_redshift}
\end{equation}
where $u(r)$ is defined in Eq. \eqref{slum}.
The observed bolometric intensity, including the first three disk crossings, is therefore
\begin{equation}
	\begin{aligned}
		\mathcal{I}_{\rm o}^{(p)}(b)
		&=\sum_{m=1}^{3}
		\left[f(r_m)-\frac{r_m f'(r_m)}{2}\right]^2
		\mathcal{I}_{\rm e}^{(p)}(r_m),\\
		&\hspace{4.6cm} r_m=r_m(b).
	\end{aligned}
	\label{eq:observed_ring_intensity}
\end{equation}
Equation~\eqref{eq:observed_ring_intensity} includes gravitational and transverse
Doppler redshift consistently with the circular motion used in the Novikov--Thorne
analysis.  For a hypothetical static emitting layer, the square bracket would instead
be replaced by $f(r_m)^2$.

\begin{figure}[t]
	\centering
	\includegraphics[scale = .55]{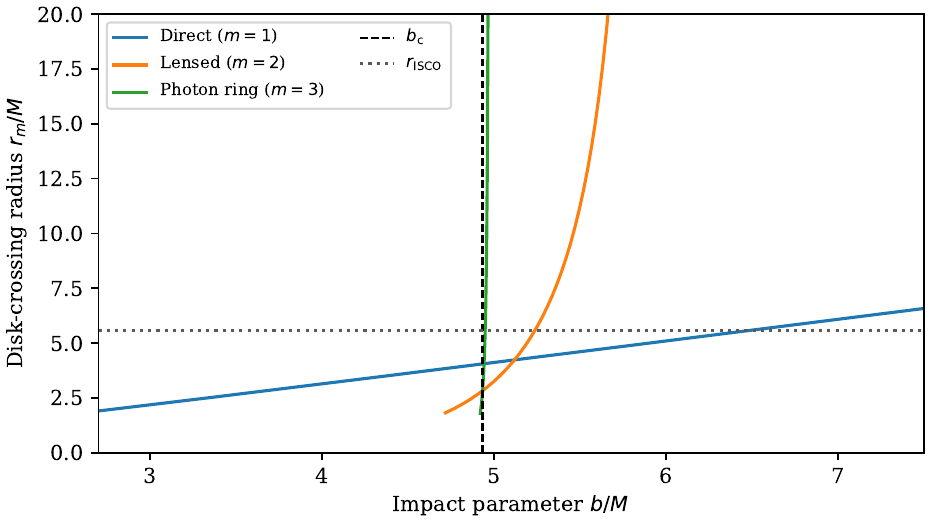}
	\caption{First three transfer functions $r_m(b)$ for $Q/M=0.5$ and
		$\xi/M^4=0.2$.  The dashed vertical line denotes the critical curve $b_{\rm c}$,
		while the dotted horizontal line marks the ISCO.  Only intersections satisfying
		$r_{\rm ISCO}\le r_m\le r_{\rm out}$ contribute to the adopted emission models. The displayed range is a crop around the critical curve and the disk inner edge.}
	\label{fig:transfer_eym}
\end{figure}

Figure~\ref{fig:transfer_eym} shows the first three transfer functions for the
representative black hole configuration $Q/M=0.5$ and $\xi/M^4=0.2$.  We obtain
\begin{equation}
	\frac{r_+}{M}=1.7907,\qquad
	\frac{r_{\rm ph}}{M}=2.7756,\qquad
	\frac{b_{\rm c}}{M}=4.9337,\qquad
	\frac{r_{\rm ISCO}}{M}=5.5658.
	\label{eq:numerical_imaging_radii}
\end{equation}
The first transfer function varies slowly and maps a broad portion of the emitting disk
onto the screen.  In contrast, the second and third functions become progressively
steeper near $b_{\rm c}$, producing narrow lensed and photon rings.

\begin{figure}[t]
	\centering
	\includegraphics[scale = .55]{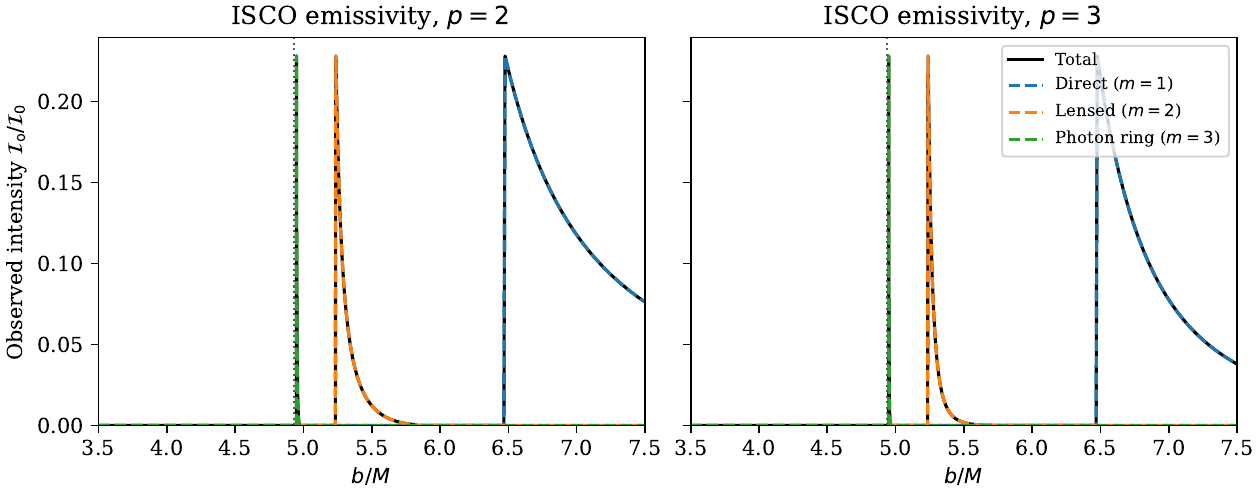}
	\caption{Observed bolometric intensity for the first three image orders and their
		sum (black) for $p=2$ and $p=3$, with $r_{\rm out}=50M$. The vertical
		line marks $b_{\rm c}$. The plotted range resolves the inner image
		structure, while the flux integration uses the full screen support.}
	\label{fig:intensity_profiles_eym}
\end{figure}

The corresponding intensity profiles are displayed in
Fig.~\ref{fig:intensity_profiles_eym}.  To quantify the relative importance of the image
orders, we define
\begin{equation}
	\mathcal{F}_m=2\pi\int_0^{\infty} b\,\mathcal{I}_{{\rm o},m}(b)\,db,
	\qquad
	\mathfrak{f}_m=\frac{\mathcal{F}_m}{\sum_{j=1}^{3}\mathcal{F}_j}.
	\label{eq:ring_flux_fraction}
\end{equation}
At large $b$, the direct ray has $r_1\sim b$ and $g\to1$. Thus the
integrand $b\mathcal{I}_{{\rm o},1}$ is proportional to $b^{1-p}$.
For $p=2$ the infinite-disk direct flux diverges logarithmically. We obtain
the integration limits for each image order from the crossing angles at both
disk edges and integrate over the full intervals, including the direct image
beyond the range shown in Fig.~\ref{fig:intensity_profiles_eym}. The resulting fractions, normalized to the sum of the first three image orders, are listed in Table~\ref{Table:ringfrac}.
\begin{table}[htbp]
	\caption{Fractions of the flux summed over the first three image orders that are carried by the direct image, the lensed ring and the photon ring. The fractions are given for the quadratic ($p=2$) and cubic ($p=3$) emissivities and for several outer radii $r_{\rm out}$ of the disk, with $Q/M=0.5$ and $\xi/M^4=0.2$.}
	\label{Table:ringfrac}
	\centering
	\setlength{\tabcolsep}{6pt}
		\begin{tabular}{cc@{\qquad}ccc}
		\hline\hline
		$r_{\rm out}/M$ & $p$ & Direct & Lensed ring & Photon ring \\
		\hline
		\(20\) & \(2\) & \(97.054\%\) & \(2.836\%\) & \(0.110\%\) \\
		\(20\) & \(3\) & \(95.815\%\) & \(4.024\%\) & \(0.162\%\) \\
		\(50\) & \(2\) & \(97.777\%\) & \(2.141\%\) & \(0.083\%\) \\
		\(50\) & \(3\) & \(95.955\%\) & \(3.889\%\) & \(0.156\%\) \\
		\(100\) & \(2\) & \(98.110\%\) & \(1.820\%\) & \(0.070\%\) \\
		\(100\) & \(3\) & \(95.993\%\) & \(3.853\%\) & \(0.155\%\) \\
		\(200\) & \(2\) & \(98.350\%\) & \(1.589\%\) & \(0.061\%\) \\
		\(200\) & \(3\) & \(96.010\%\) & \(3.836\%\) & \(0.154\%\) \\
		\hline\hline
	\end{tabular}
\end{table}
At $r_{\rm out}=50M$, the higher-order images contribute $2.224\%$ for
$p=2$ and $4.045\%$ for $p=3$. The lensed and photon-ring fluxes nearly
saturate as the disk extends outward, whereas the direct flux continues to
grow for $p=2$. This accounts for the stronger cutoff dependence of the
quadratic-model fractions.

\begin{figure}[t]
	\centering
	\includegraphics[width=0.8\columnwidth]{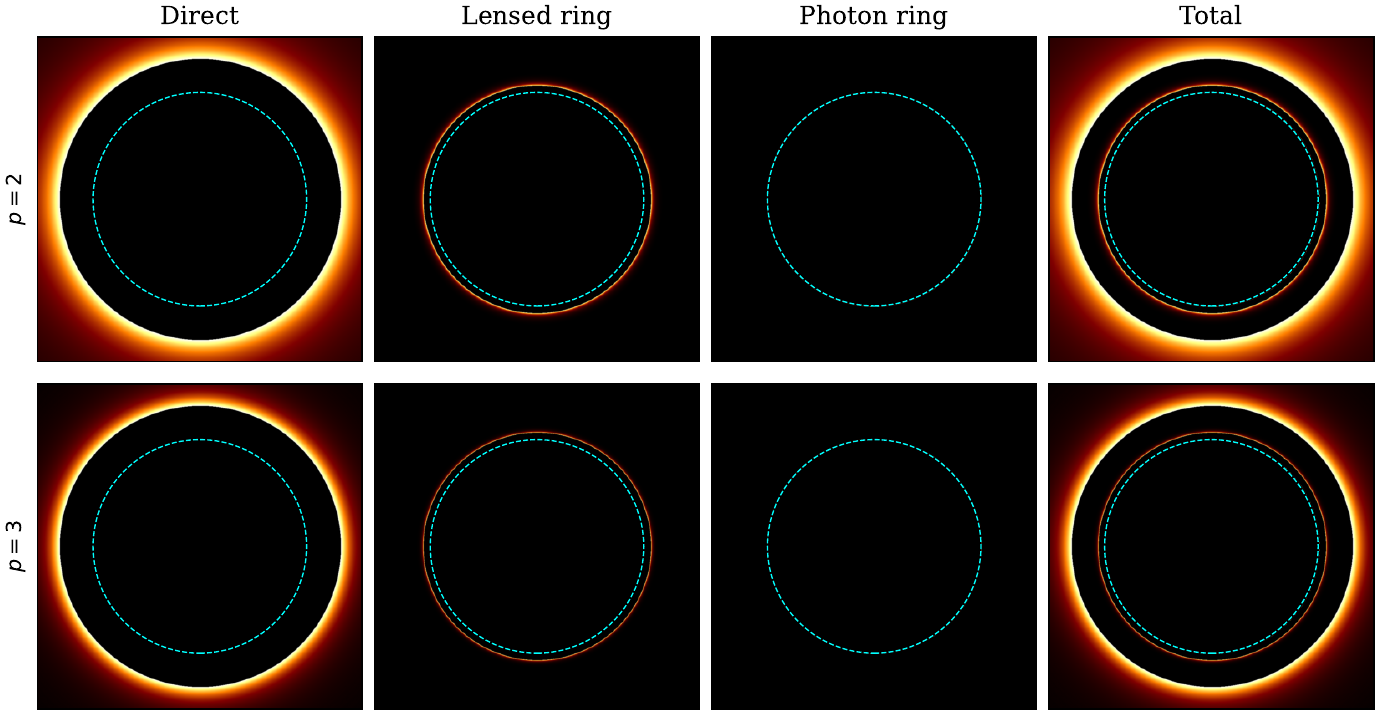}
	\caption{Central crops of the face-on images for the two finite-disk emissivities.
		The columns show the direct, lensed-ring, photon-ring, and total intensities
		on a common linear scale within each row. The cyan circle marks the critical
		curve $b=b_{\rm c}$. The extent of the central brightness depression
		depends on the emitting disk.}
	\label{fig:images_eym}
\end{figure}

Figure~\ref{fig:images_eym} presents the face-on observational appearance.  The broad
outer annulus is the direct image of the disk, whereas strong deflection creates a much
narrower lensed ring close to the critical curve.  The photon ring lies still closer to
$b_{\rm c}$ and is barely resolved on a linear intensity scale.  Changing the emissivity
from $p=2$ to $p=3$ suppresses the outer part of the direct image and concentrates the
radiation toward its inner edge, but it does not move $b_{\rm c}$, because the latter is
fixed solely by the null geodesics of Eq.~\eqref{fr}.  Hence $Q$ and $\xi$ determine the
geometric ring scale through $r_{\rm ph}$ and $b_{\rm c}$, while the disk prescription
mainly determines the radial brightness distribution and the apparent size of the dark
central region.  This separation is essential when attempting to infer spacetime
parameters from a horizon-scale image.

\section{Massless Scalar Quasinormal Modes}\label{Sec4}
The study of quasinormal modes began with the work of Vishveshwara \cite{vishveshwara1970stability,vishveshwara1970scattering} and was developed by Chandrasekhar \cite{chandrasekhar1991non,chandrasekhar1998mathematical}, and Ref.~\cite{berti2009qnmreview} is a comprehensive review. The frequencies are computed with the WKB approximation \cite{schutz1985black,iyer1987black,konoplya2003quasinormal,matyjasek2017quasinormal,konoplya2019higher}, with Leaver's continued fraction method \cite{leaver1985analytic}, by time-domain integration \cite{gundlach1994late}, or by fitting the effective potential to a solvable form \cite{heidari2023investigation,heidari2024exploring,dong2025thermodynamic,zhang2025new,dong2025some,herceg2025noncommutative}. Here we follow the last approach and test it by direct integration.
Let us  consider a minimally coupled massless test scalar on the fixed background of Eq.~\eqref{ds2}.
		Inserting 
\begin{equation}
		\Phi=e^{-i\omega t}Y_{\ell m}(\theta,\phi)\psi(r)/r
		\end{equation}
		into $\Box\Phi=0$ gives
\begin{equation}
		\frac{d^2\psi}{d r^{*2}}+\bigl[\omega^2-V_\ell(r)\bigr]\psi=0,
		\end{equation}
		where the scalar potential is
		\begin{equation}
			V_\ell(r)=f(r)\left[\frac{\ell(\ell+1)}{r^2}+\frac{f'(r)}{r}\right], \quad \ell=0,1,\ldots,
			\label{Veff}
		\end{equation}
		and the coordinate is defined by
		\begin{equation}
			r^{*}=\int\frac{\mathrm{d}r}{f(r)}.
	\end{equation}
With the time convention above, the quasinormal boundary conditions are $\psi\sim e^{-i\omega r^*}$ at the event horizon and $\psi\sim e^{+i\omega r^*}$ at infinity \cite{berti2009qnmreview,leaver1985analytic}. We write $\omega=\omega_R-i\gamma$ with $\gamma>0$ for damped modes. The calculation describes test-field scattering and ringdown. The gravitational spectrum requires perturbing the coupled metric and Yang--Mills equations.
\begin{figure}[ht!]
	\centering
	\includegraphics[scale = .7]{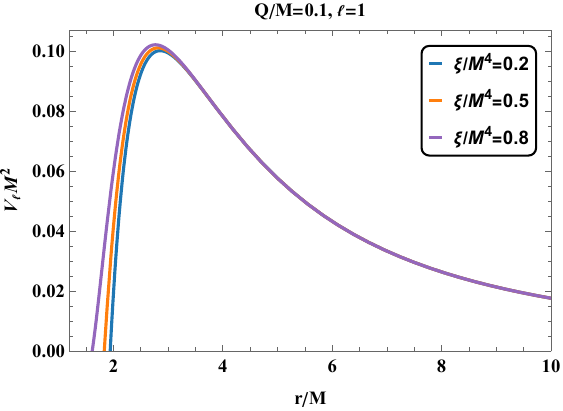} \hspace{0.2cm}
	\includegraphics[scale = .7]{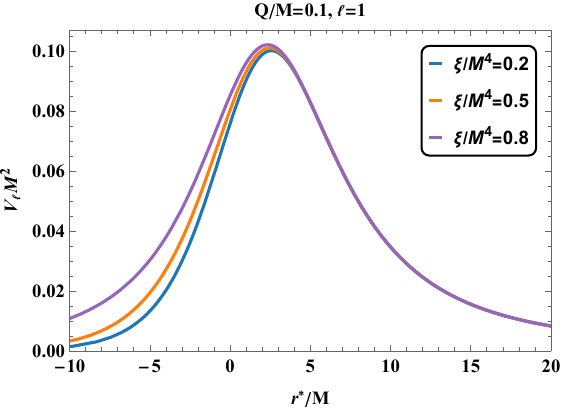} \hspace{-0.2cm}\\
	\caption{Massless scalar potential at fixed $Q/M=0.1$ as a function of the areal radius (left) and tortoise coordinate (right).}
	\label{fig:Veff}
\end{figure}
Figure~\ref{fig:Veff} shows that increasing $\xi$ raises the scalar potential peak over the parameter range studied. We use the full barrier in the numerical calculation and a local approximation to assess the accuracy of the analytic fit.

\begin{figure}[ht!]
	\centering
	\includegraphics[scale = .7]{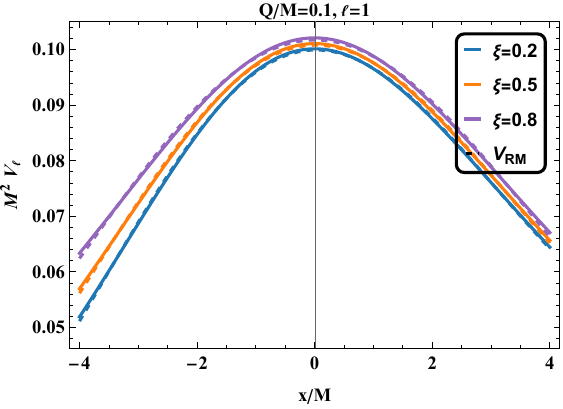} \hspace{-0.2cm}\\
	\caption{Exact scalar potentials (solid) and local Rosen--Morse fits (dashed) at $Q/M=0.1$ and $\ell=1$. Here $x=0$ is the peak of each exact potential.}
	\label{fig:VRM}
\end{figure}

Let $x=r^*-r^*_{\rm peak}$, so $x=0$ at the maximum of the scalar potential. Following Ref.~\cite{heidari2023investigation}, we approximate the barrier near the peak by the Rosen--Morse form \cite{rosen1932vibrations}
\begin{equation}
  V_{\rm RM}(x)=\frac{V_0}{\cosh^2[\alpha(x-\bar{x})]}+V_1\tanh[\alpha(x-\bar{x})].
  \label{VRM}
\end{equation}
We fit the four parameters by least squares over the window $|x|\le4M$. Figure~\ref{fig:VRM} shows the fits for $\ell=1$, and Table~\ref{Table:RMfits} reports the parameters, the root-mean-square potential residual and the changes when the half-width is varied to $3M$ and $5M$. The fitted potential tends to $\pm V_1$ at its two ends while the exact scalar potential tends to zero. This difference can bias the fitted frequencies even when the local residual is small.
For the surrogate potential the sum of the two asymptotic wave numbers satisfies
\begin{equation}
  \frac{\sqrt{\omega^2-V_1}+\sqrt{\omega^2+V_1}}{2}
  = \sqrt{V_0-\alpha^2/4}-i\alpha\!\left(n+\frac12\right),
  \label{RMQNMs}
\end{equation}
where the wave numbers are continued from the positive real branch, and $n$ is the overtone index. The minus sign of the imaginary term follows from $e^{-i\omega t}$. The comparison below focuses on the fundamental modes ($n=0$).

The frequencies in the direct-integration columns were obtained without fitting, by integrating the radial equation from the horizon (with a Frobenius series) and from infinity (along a complex ray) and requiring the two solutions to match at a real radius. The results are insensitive to the starting radius, the ray angle, the series order and the matching point, with changes in $M\omega$ below $2\times10^{-12}$. For the Schwarzschild $\ell=1$ fundamental mode the method gives $M\omega=0.292936-0.097660i$ \cite{berti2009qnmreview}.
\begin{table}[htbp]
  \caption{Fundamental scalar modes at $Q/M=0.1$. The last two columns give the maximum absolute shifts in $M\omega_R$ and $M\gamma$ from varying the Rosen--Morse window to $3M$ and $5M$ about the fiducial $4M$ half-width.}
  \label{Table:QNMs}
  \centering
  \setlength{\tabcolsep}{7pt}
  \begin{tabular}{cccccc}
  \hline\hline
  $\xi/M^4$ & $\ell$ & $M\omega$ (Rosen--Morse) & $M\omega$ (direct) & $10^3\Delta_R$ & $10^3\Delta_\gamma$ \\
  \hline
  \(0.2\) & \(1\) & \(0.299485-0.096855\,i\) & \(0.295030-0.095446\,i\) & \(0.44\) & \(1.15\) \\
  \(0.2\) & \(2\) & \(0.489575-0.094206\,i\) & \(0.486934-0.094743\,i\) & \(0.13\) & \(1.07\) \\
  \(0.2\) & \(3\) & \(0.681616-0.093402\,i\) & \(0.679953-0.094562\,i\) & \(0.32\) & \(1.04\) \\
  \(0.5\) & \(1\) & \(0.302892-0.092809\,i\) & \(0.297104-0.091331\,i\) & \(0.27\) & \(1.34\) \\
  \(0.5\) & \(2\) & \(0.494335-0.090070\,i\) & \(0.490715-0.091016\,i\) & \(0.26\) & \(1.25\) \\
  \(0.5\) & \(3\) & \(0.687766-0.089228\,i\) & \(0.685442-0.090966\,i\) & \(0.56\) & \(1.22\) \\
  \(0.8\) & \(1\) & \(0.306489-0.087823\,i\) & \(0.298115-0.086510\,i\) & \(0.15\) & \(1.77\) \\
  \(0.8\) & \(2\) & \(0.499580-0.084627\,i\) & \(0.494304-0.086341\,i\) & \(0.53\) & \(1.69\) \\
  \(0.8\) & \(3\) & \(0.694615-0.083645\,i\) & \(0.691206-0.086349\,i\) & \(0.90\) & \(1.66\) \\
  \hline\hline
  \end{tabular}
\end{table}
Both methods give increasing $\omega_R$ and decreasing $\gamma$ with $\xi$ for the three multipoles in Table~\ref{Table:QNMs}. Relative to direct integration, the fit differs by up to $2.81\%$ in the real frequency and $3.13\%$ in the damping rate. These differences can exceed the fit-window sensitivity. We use the direct integrations for quantitative conclusions and the fitted potential to illustrate the barrier dependence.

The same metric must be used in each literature comparison. At fixed $Q$, our parameter $\xi$ equals $\lambda$ in Ref.~\cite{jusufi2021quasinormal}, and equals $Q^2\xi_{\rm G}$ when $\xi_{\rm G}$ denotes the curvature coupling of Ref.~\cite{gogoi2024constraints}. The benchmark quoted from Ref.~\cite{jusufi2021quasinormal} (its Table~V) has $\lambda=0$. The benchmark of Ref.~\cite{gogoi2024constraints} (its Table~1), with $Q/M=0.3$ and $\xi_{\rm G}/M^2=0.1$, corresponds to $\xi=Q^2\xi_{\rm G}$. Table~\ref{Table:QNMs2} lists the comparisons at these two distinct couplings.

\begin{table}[htbp]
	\caption{Matched fundamental scalar benchmarks at $Q/M=0.3$. The coupling $\xi$ is related to that of Ref.~\cite{gogoi2024constraints} by $\xi=Q^2\xi_{\rm G}$, with $\xi_{\rm G}/M^2=0.1$. The $\xi=0$ values in the last column are sixth-order WKB results from Ref.~\cite{jusufi2021quasinormal}, and the $\xi=Q^2\xi_{\rm G}$ values are sixth-order Pad\'e-averaged WKB results from Ref.~\cite{gogoi2024constraints}.}
	\label{Table:QNMs2}
	\centering
	\setlength{\tabcolsep}{8pt}
	\begin{tabular}{ccccc}
		\hline\hline
		$\xi$ & $\ell$ & $M\omega$ (Rosen--Morse) & $M\omega$ (direct) & $M\omega$ (published WKB) \\
		\hline
		\(0\) & \(1\) & \(0.301458-0.099470\,i\) & \(0.297537-0.098106\,i\) & \(0.2975-0.0982\,i\) \\
		\(0\) & \(2\) & \(0.493380-0.096831\,i\) & \(0.491181-0.097219\,i\) & \(0.4912-0.0972\,i\) \\
		\(Q^2\xi_{\rm G}\) & \(1\) & \(0.301561-0.099360\,i\) & \(0.297617-0.098000\,i\) & \(0.297616-0.098004\,i\) \\
		\(Q^2\xi_{\rm G}\) & \(2\) & \(0.493520-0.096724\,i\) & \(0.491302-0.097122\,i\) & \(0.491302-0.097122\,i\) \\
		\hline\hline
	\end{tabular}
\end{table}

\begin{table}[htbp]
  \caption{Rosen--Morse parameters of the massless scalar potential at the fiducial window $|x|\le4M$. Parentheses give the maximum change in the last digits when the half-width is varied to $3M$ and $5M$, rounded up. The last column is the root-mean-square residual $\sigma_V$ for the fiducial window. The rows with $Q/M=0.3$ have $\xi=0$ and $\xi=Q^2\xi_{\rm G}$, with $\xi_{\rm G}/M^2=0.1$.}
  \label{Table:RMfits}
  \centering
  \setlength{\tabcolsep}{6pt}
  \begin{tabular}{cccccccc}
  \hline\hline
  $Q/M$ & $\xi/M^4$ & $\ell$ & $M^2 V_0$ & $M^2 V_1$ & $M\alpha$ & $\bar{x}/M$ & $10^4 M^2\sigma_V$ \\
  \hline
  \(0.1\) & \(0.2\) & \(1\) & \(0.09871(12)\) & \(0.02207(210)\) & \(0.19691(291)\) & \(-0.5465(699)\) & \(2.07\) \\
  \(0.1\) & \(0.2\) & \(2\) & \(0.24585(46)\) & \(0.06106(577)\) & \(0.19261(294)\) & \(-0.6229(781)\) & \(4.78\) \\
  \(0.1\) & \(0.2\) & \(3\) & \(0.46686(95)\) & \(0.11930(1121)\) & \(0.19133(294)\) & \(-0.6460(803)\) & \(8.83\) \\
  \(0.1\) & \(0.5\) & \(1\) & \(0.10010(14)\) & \(0.01676(153)\) & \(0.18735(299)\) & \(-0.4296(497)\) & \(2.47\) \\
  \(0.1\) & \(0.5\) & \(2\) & \(0.25081(22)\) & \(0.04737(426)\) & \(0.18246(293)\) & \(-0.4996(567)\) & \(5.68\) \\
  \(0.1\) & \(0.5\) & \(3\) & \(0.47706(34)\) & \(0.09298(828)\) & \(0.18096(290)\) & \(-0.5205(584)\) & \(10.47\) \\
  \(0.1\) & \(0.8\) & \(1\) & \(0.10158(32)\) & \(0.00799(108)\) & \(0.17601(364)\) & \(-0.2114(336)\) & \(3.23\) \\
  \(0.1\) & \(0.8\) & \(2\) & \(0.25636(73)\) & \(0.02234(296)\) & \(0.16972(350)\) & \(-0.2443(374)\) & \(7.56\) \\
  \(0.1\) & \(0.8\) & \(3\) & \(0.48863(134)\) & \(0.04352(568)\) & \(0.16778(345)\) & \(-0.2529(380)\) & \(14.00\) \\
  \(0.3\) & \(0.0\) & \(1\) & \(0.10036(21)\) & \(0.02481(250)\) & \(0.20294(302)\) & \(-0.5854(811)\) & \(2.02\) \\
  \(0.3\) & \(0.0\) & \(2\) & \(0.24957(70)\) & \(0.06790(675)\) & \(0.19885(309)\) & \(-0.6601(892)\) & \(4.73\) \\
  \(0.3\) & \(Q^2\xi_{\rm G}/M^4\) & \(1\) & \(0.10040(21)\) & \(0.02470(248)\) & \(0.20268(301)\) & \(-0.5834(805)\) & \(2.03\) \\
  \(0.3\) & \(Q^2\xi_{\rm G}/M^4\) & \(2\) & \(0.24971(68)\) & \(0.06763(671)\) & \(0.19858(308)\) & \(-0.6581(886)\) & \(4.73\) \\
  \hline\hline
  \end{tabular}
\end{table}

One can rule out exponentially growing scalar modes in the exterior without fitting the potential. If $\operatorname{Im}\omega>0$, both quasinormal boundary conditions make $\psi$ decay at the two ends of the tortoise coordinate. Multiplying the radial equation by $\bar\psi$ and integrating by parts gives
\begin{equation}
  \omega^2\int |\psi|^2\,dx
  =\int\!\left[
  \left|\frac{d\psi}{dx}-\frac{f}{r}\psi\right|^2
  +f\,\frac{\ell(\ell+1)}{r^2}|\psi|^2
  \right]dx\ \ge0.
\end{equation}
The identity uses $d(f/r)/dx+(f/r)^2=f f'(r)/r$. For a nontrivial growing mode, $\omega^2$ would be complex or negative. This establishes scalar mode stability in the exterior.

At extremality the horizon itself requires a separate check. In ingoing coordinates $v=t+r^*$ let $\Psi(v,r)=r\Phi_{\ell=0}(v,r)$ be the spherical scalar perturbation. Since $f(r_{\rm e})=f'(r_{\rm e})=0$, the wave equation gives $\partial_v H_0=0$ at $r_{\rm e}$, where $H_0=\partial_r\Psi|_{r_{\rm e}}$. Differentiating the equation once in $r$ gives
\begin{equation}
  2\,\partial_v\partial_r^2\Psi\big|_{r_{\rm e}}
       =-f''(r_{\rm e})\left[H_0-\Psi(v,r_{\rm e})/r_{\rm e}\right].
\end{equation}
For nonzero $H_0$ and a decaying horizon field, the second transverse derivative grows linearly in $v$. This is the scalar Aretakis instability of a degenerate horizon \cite{aretakis2015horizon,katagiri2022aretakis}. The heat capacity and exterior mode test characterize different aspects of the solution. Stability under coupled gravitational and Yang--Mills perturbations remains an open question here.
\section{Conclusion}\label{Sec10} 
We investigated the thermodynamic properties, accretion signatures, and massless scalar perturbations of static, spherically symmetric regular black holes in nonminimal Einstein–Yang–Mills gravity. The analysis connects the horizon structure and circular-orbit dynamics to disk radiation, face-on images, and scalar ringdown within the same spacetime. Particular attention was paid to the effective coupling \(\xi=qQ^{2}\), the parameter domain admitting an event horizon, and the recovery of the RN and Schwarzschild limits. All black-hole accretion and perturbation results were evaluated within the admissible horizon domain.

The horizon analysis establishes a coupling-dependent boundary separating black holes from horizonless configurations. At fixed mass, increasing the magnetic charge or effective coupling reduces the outer-horizon radius over the investigated range. The inner and outer horizons merge at a finite-mass extremal configuration, where the Hawking temperature vanishes. The fixed-charge, fixed-coupling heat capacity is positive immediately above extremality and becomes negative at sufficiently large horizon radii. These results characterize the local thermal response of the stationary branch. Determining whether evaporation approaches the extremal configuration requires a dynamical treatment incorporating semiclassical backreaction.

The timelike geodesic analysis shows that the magnetic charge and nonminimal coupling modify the angular velocity, specific energy, and specific angular momentum of circular orbits. Over the parameter range examined, increasing either parameter moves the exterior ISCO inward. The magnetic charge produces the larger variation in the examples considered, while the coupling introduces a smaller additional correction. The lower specific energy at the ISCO increases the binding energy available for radiation and consequently raises the zero-torque Novikov–Thorne efficiency. The calculated efficiencies recover the standard Schwarzschild value of approximately \(5.72\%\) and the extremal RN value of approximately \(8.14\%\).

These orbital changes are reflected in the disk emission. At a common mass and accretion-rate normalization, larger charge and coupling increase the peak energy flux and effective temperature and shift their maxima toward smaller radii. The differential luminosity exhibits a corresponding enhancement and inward displacement of its maximum, while the spectral luminosity increases across the frequency range investigated. The resulting trends relate the displacement of the disk inner edge to a more concentrated release of binding energy. Their quantitative interpretation follows the assumptions of a stationary, geometrically thin disk with vanishing torque at the ISCO and the adopted treatment of photon emission.

The complementary ray-tracing calculation describes a finite, optically thin equatorial emitting layer. Its transfer functions distinguish the broad direct image from the increasingly narrow and demagnified lensed and photon-ring contributions. Gravitational and transverse Doppler shifts were included consistently with circular emitter motion. For the representative configuration \(Q/M=0.5\), \(\xi/M^{4}=0.2\), and outer disk radius \(50M\), the higher-order images contribute approximately \(2.224\%\) and \(4.045\%\) of the flux summed over the first three image orders for the quadratic and cubic emissivities, respectively. The direct image therefore dominates both emission models, although a steeper emissivity increases the relative importance of the inner lensed structure.

The imaging results also demonstrate the importance of the emission prescription and disk extent. The quadratic emissivity gives a direct flux that grows logarithmically with the outer radius, making a finite disk boundary essential for well-defined integrated fractions. The cubic profile shows weaker sensitivity to the outer cutoff. Changing the emissivity redistributes the observed brightness and alters the apparent central brightness depression, while the critical curve remains determined by the spacetime geometry. Consequently, extracting geometric information from an image requires simultaneous modeling of the emitting material and its radial support.

For massless scalar perturbations, independent integration of the full radial equation shows that increasing the effective coupling at fixed magnetic charge raises the fundamental oscillation frequency and reduces the damping rate for the multipoles examined. The corresponding scalar response oscillates faster and persists longer. The local Rosen–Morse approximation reproduces these trends, but its frequencies exhibit systematic differences of up to approximately three percent relative to direct integration. The numerical solutions therefore provide the quantitative basis for the spectral conclusions. Comparisons using matched parameter conventions also recover the available RN and nonminimal benchmarks.

Finally, the exterior scalar problem admits an integral argument excluding exponentially growing modes. At exact extremality, however, the conserved spherical scalar quantity on the degenerate horizon allows transverse derivatives to grow, revealing the Aretakis instability under the stated conditions. Positive near-extremal heat capacity, exterior scalar mode stability, and extremal horizon behavior thus characterize distinct aspects of the solution. Establishing stability under coupled gravitational and Yang–Mills perturbations remains an important extension. Together with more realistic disk emission, inclined viewing geometries, and backreaction, that analysis would strengthen the connection between the calculated accretion and scalar signatures and future observational tests of nonminimal Einstein–Yang–Mills black holes.
	\hspace{4cm}
	\section*{Acknowledgements}
	The research of S.H. and L.M.N was supported by the  project  PID2023-148409NB-I00, financed by MI-CIU/AEI/10.13039/501100011033, and by the Department of Education of Junta de Castilla y Le\'on and FEDER (Reference: CLU-2023-1-05).
	H. H. is grateful to Excellence project FoS UHK 2203/2025-2026 for the financial support.
	\nocite{*}
	
	\bibliographystyle{ieeetr}
	\bibliography{ref.bib}
\end{document}